\documentclass{IEEEtran}
\usepackage{cite}
\usepackage{amsmath,amssymb,amsfonts}
\usepackage{algorithmic}
\usepackage{graphicx}
\usepackage{textcomp}
\def\BibTeX{{\rm B\kern-.05em{\sc i\kern-.025em b}\kern-.08em
    T\kern-.1667em\lower.7ex\hbox{E}\kern-.125emX}}

\newtheorem{remark}{Remark}

\usepackage{flushend}
\ifdefined\pdfminorversion
\fi
\usepackage[hidelinks]{hyperref}
\hypersetup{pdftitle={Geometric Convergence of a Single-Loop Actor-Critic Iteration for Discrete-Time LQR}}
\usepackage[nameinlink]{cleveref}
\Crefname{theorem}{Theorem}{Theorems}
\Crefname{lemma}{Lemma}{Lemmas}
\Crefname{section}{Section}{Sections}
\Crefname{subsection}{Section}{Sections}
\Crefname{remark}{Remark}{Remarks}
\Crefname{figure}{Fig.}{Figs.}
\Crefname{appendix}{Appendix}{Appendices}
\Crefname{subappendix}{Appendix}{Appendices}

\newtheorem{theorem}{Theorem}
\newtheorem{lemma}{Lemma}
\newcommand{\R}{\mathbb R}
\newcommand{\T}{\mathcal T}
\newcommand{\cQ}{\mathcal Q}
\newcommand{\diag}{\operatorname{diag}}
\newcommand{\norm}[1]{\lVert#1\rVert_2}
\newcommand{\trans}{^{\mathsf T}}

\allowdisplaybreaks[1]
\begin{document}
\title{Geometric Convergence of a Single-Loop Actor-Critic Iteration for Discrete-Time LQR}
\author{Hyunjun~Na and Donghwan~Lee%
\thanks{The authors are with the School of Electrical Engineering, KAIST, 291 Daehak-ro, Yuseong-gu, Daejeon 34141, Korea (e-mail: nhjun@kaist.ac.kr; donghwan@kaist.ac.kr).}}

\maketitle

\begin{abstract}
We study the closed-loop stability and convergence of a coupled single-loop actor-critic iteration for the undiscounted discrete-time linear quadratic
regulator (LQR). Each iteration pairs a single action-gradient step on the
current quadratic critic estimate with a single Bellman update under
the updated feedback gain. This avoids full policy evaluation between policy
updates. For any fixed critic stepsize up to unity, any stabilizing initial
gain, and any positive definite initial critic, we prove that all sufficiently
small constant actor stepsizes preserve closed-loop stability at every iterate
and yield geometric convergence of both the gain and the critic to their
optimal values, even when the critic sequence is nonmonotone. When the initial
critic additionally dominates its own Bellman backup, we obtain an explicit
actor stepsize interval, monotone critic convergence, and a geometric matrix
error bound valid from the first iteration. Finally, examples illustrate why the stabilizing actor stepsize threshold
may need to shrink as the critic stepsize decreases and why critic
stepsizes exceeding unity can cause divergence.
\end{abstract}


\section{Introduction}
\label{sec:introduction}

The optimal control of linear systems, and the discrete-time linear quadratic
regulator (LQR) in particular, has a long tradition in control theory
\cite{bertsekas,lewis}. Dynamic programming methods such as value iteration
and policy iteration provide foundational paradigms for computing optimal
feedback gains, and their action-value (Q-function) formulations have also
become central to reinforcement learning (RL) and adaptive dynamic programming
\cite{sutton,bradtke,lee}. More recently, policy-based methods—including
policy gradient and actor-critic algorithms—have attracted considerable
attention in LQR as a canonical benchmark for continuous state-action
control \cite{fazel}.

Classical policy iteration keeps the closed-loop system stable at every step
because it evaluates each policy exactly before updating it. In practice,
however, actor-critic methods skip full evaluation and alternate one policy
improvement step with one partial critic update. Most convergence analyses for actor-critic methods target discounted
Markov decision processes (MDPs) with bounded stage costs, where every
policy has a finite value function and no stabilization issue arises.
Undiscounted LQR, by contrast, involves unbounded quadratic costs: a
feedback gain can incur an infinite total cost even though a single
Bellman backup under that gain yields a finite quadratic function. As a result, an actor can lower its current action-value estimate at
every state and still choose a destabilizing gain. This raises a natural
question: under what conditions can one gradient step followed by one Bellman
backup keep the system stable all the way to the optimal gain?

Motivated by this question, in this paper we study a coupled single-loop
actor-critic iteration for undiscounted discrete-time LQR using linear state
feedback and a quadratic critic. Both updates use the same current critic: the
actor takes a single step along the negative action gradient, and the critic
performs a single Bellman update under the resulting gain. When the
critic equals the exact infinite-horizon action value of the current gain, the
actor direction agrees up to scale with the LQR natural policy gradient studied
in~\cite{fazel}. In
the coupled iteration studied here, however, the action gradient generally
leaves a gap to the minimizing action, and the critic updates before the
current policy has been fully evaluated.

Closely related coupled updates have been studied in several settings.
In \cite{radac}, an action-gradient step is combined with a one-step
target under the updated controller; however, the monotonicity lemma
requires starting from the exact action value of an admissible controller,
and convergence to the optimal pair is left open for general function
updates. Policy updates coupled to one-step evaluation are analyzed for
discounted MDPs in \cite{fu,liu}, where discounting automatically ensures
finite value functions and avoids the closed-loop stabilization issue
inherent to undiscounted LQR. In the LQR setting, the same actor
direction is paired with a least-squares temporal-difference critic in
\cite{zhou}, but the analysis assumes uniform Schur stability along the
entire policy sequence. Similarly, a single-sample actor-critic
algorithm is studied in \cite{chen}, yet the iterates are also restricted
to a uniformly stabilizing, bounded class of gains. In contrast, we
isolate the deterministic matrix backup and directly address whether the
coupled iteration itself preserves closed-loop stability at every
iterate---all the way to the optimal pair---when only the initial gain is
known to be stabilizing.

\emph{Contributions.}
First, when the initial critic satisfies a Bellman inequality, we obtain an
explicit actor stepsize interval that ensures closed-loop stability, monotone
critic decrease, and a geometric error bound from the first iteration
(\Cref{thm:main}). Second, we remove this condition and prove that for
any fixed critic stepsize up to unity, any stabilizing initial gain, and any
positive definite initial critic, all sufficiently small constant actor
stepsizes still preserve stability at every step and yield geometric
convergence, even when the critic sequence is nonmonotone
(\Cref{thm:arbitrary}). Finally, \Cref{sec:examples} presents examples
illustrating the limits of the stepsize conditions, including transient
destabilization as the critic stepsize decreases and divergence under critic
overrelaxation.

\emph{Notation.}
We denote by $\R^n$ and $\R^{n\times m}$ the sets of $n$-dimensional real
vectors and $n\times m$ real matrices, respectively, and by $M\trans$ the
transpose of a matrix $M$. For symmetric matrices $M$ and $N$, $M\succ0$
($M\succeq0$) denotes that $M$ is positive definite (positive semidefinite),
and $M\preceq N$ denotes the Loewner order $N-M\succeq0$. We write
$\rho(\cdot)$ for the spectral radius, $\norm{\cdot}$ for the spectral norm,
and $\lambda_{\min}(\cdot)$ and $\lambda_{\max}(\cdot)$ for the minimum and
maximum eigenvalues of a symmetric matrix, respectively. The identity matrix
of appropriate dimension is denoted by $I$, and $\diag(\cdot)$ denotes a
block-diagonal matrix.

\section{Problem formulation and algorithm}
\subsection{Problem formulation}
Consider the discrete-time linear time-invariant (LTI) system
\begin{equation}
 x_{t+1}=Ax_t+Bu_t, \qquad t=0,1,\ldots,
 \label{eq:plant}
\end{equation}
where $x_t\in\R^n$ is the state, $u_t\in\R^m$ is the control input, and
$A\in\R^{n\times n}$ and $B\in\R^{n\times m}$ are the system matrices.
The objective of the undiscounted infinite-horizon LQR problem is to find a
control policy that minimizes the quadratic cost
\[
 J(x_0)=\sum_{t=0}^{\infty}\bigl(x_t\trans Qx_t+u_t\trans Ru_t\bigr),
\]
where $Q\in\R^{n\times n}$ and $R\in\R^{m\times m}$ are symmetric weighting
matrices. Throughout this paper, we assume that $(A,B)$ is stabilizable,
$Q\succ0$, and $R\succ0$. Consider a linear state-feedback policy $u_t=-Kx_t$ with gain
$K\in\R^{m\times n}$. When $K$ is stabilizing (i.e., $\rho(A-BK)<1$), the
resulting infinite-horizon state-value function is quadratic in the initial
state, $J^K(x)=x\trans P^K x$, where $P^K\succ0$ is the unique solution of
the discrete-time Lyapunov equation
\[
 P^K=Q+K\trans RK+(A-BK)\trans P^K(A-BK).
\]

To formulate the actor-critic iteration in terms of action values, define
the action-value (Q) function $\cQ^K(x,u)$ as the infinite-horizon cost
incurred by applying an arbitrary initial input $u\in\R^m$ at state
$x\in\R^n$ and following $u_t=-Kx_t$ thereafter. Introducing the augmented
vector $z=[x\trans,u\trans]\trans\in\R^{n+m}$, we have
\[
 \cQ^K(x,u):=x\trans Qx+u\trans Ru+J^K(Ax+Bu)=z\trans H^K z,
\]
where $H^K=C+F\trans P^K F$, with $C=\diag(Q,R)$ and $F=[A\;B]$.
Defining $L_K=[I,\,-K\trans]\trans$ and $\Phi_K=L_KF$, the augmented vector
evolves as $z'=\Phi_K z$ when the next input follows gain $K$. Consequently,
the Q-Bellman identity $\cQ^K(x,u)=z\trans Cz+\cQ^K(Ax+Bu,-K(Ax+Bu))$ takes
the compact matrix form $H^K=\T_K(H^K)$, where
\[
 \T_K(H):=C+\Phi_K\trans H\Phi_K
\]
is the Bellman evaluation operator on symmetric critic matrices.

Motivated by this quadratic structure, we parameterize the current critic
at iteration $k$ as $\cQ_k(x,u)=z\trans H_k z$, where $H_k\in\R^{(n+m)\times(n+m)}$
is symmetric and partitioned conformably with $z=[x\trans,u\trans]\trans$ as
\[
 H_k=\begin{bmatrix}X_k&D_k\trans\\D_k&U_k\end{bmatrix},
 \quad X_k\in\R^{n\times n},\; D_k\in\R^{m\times n},\; U_k\in\R^{m\times m}.
\]
For any symmetric matrix $H\in\R^{(n+m)\times(n+m)}$ with the same partition,
we also write $X$, $D$, and $U$ for its $(1,1)$, $(2,1)$, and
$(2,2)$ blocks, respectively. We use $X^*$, $D^*$, and $U^*$ for the
corresponding blocks of $H^*$.

\subsection{Single-loop actor-critic iteration}
Rather than solving the Bellman equation $H^K=\T_K(H^K)$ to completion before
each policy update as in exact policy iteration, we couple a single actor
gradient step with a single Bellman update using the current critic $H_k$.
Let $\alpha>0$ be the actor stepsize and $\beta>0$ the critic stepsize, both
held fixed along a run. The coupled iteration is
\begin{equation}
 \begin{aligned}
 K_{k+1}&=K_k-\alpha(U_kK_k-D_k),\\
 H_{k+1}&=(1-\beta)H_k+\beta\bigl(C+\Phi_{K_{k+1}}\trans H_k\Phi_{K_{k+1}}\bigr).
 \end{aligned}
 \label{eq:algorithm}
\end{equation}
In the actor update, since $\nabla_u\cQ_k(x,-K_kx)=2(D_k-U_kK_k)x$,
the first line of \eqref{eq:algorithm} corresponds to a single negative
action-gradient step of stepsize $\alpha/2$ for every state $x$. In the critic update, $H_{k+1} = H_k + \beta(\T_{K_{k+1}}(H_k) - H_k)$
performs a relaxed one-step Bellman update toward the target
$z\trans Cz+\cQ_k(x',-K_{k+1}x')$, where $x'=Ax+Bu$, evaluated under the
updated gain $K_{k+1}$ using the same $H_k$. The choice $\beta=1$
corresponds to a full one-step backup. For the analysis, define the
relaxed operators
\[
 \begin{aligned}
 \mathcal L_{\beta,K}(X)&=(1-\beta)X+\beta\Phi_K\trans X\Phi_K,\\
 \T_{\beta,K}(H)&=\beta C+\mathcal L_{\beta,K}(H),
 \end{aligned}
\]
so that $H_{k+1}=\T_{\beta,K_{k+1}}(H_k)$. For $0<\beta\le1$, the linear
map $\mathcal L_{\beta,K}$ preserves positive semidefiniteness and
$\T_{\beta,K}$ preserves the Loewner order.


\section{Convergence under an initial Bellman inequality}
We first establish an explicit actor stepsize interval and monotone
geometric convergence when the initial critic dominates its own Bellman
backup. Let $P^*$ denote the stabilizing solution of the discrete
algebraic Riccati equation for \eqref{eq:plant}. The optimal action-value
matrix and gain satisfy
\[
\begin{aligned}
 H^* &= C + F\trans P^* F = \T_{K^*}(H^*), \\
 K^* &= (U^*)^{-1} D^*.
\end{aligned}
\]
These identities follow by minimizing the optimal quadratic action value in
$u$ \cite{fazel,lee}. In particular, $H^*\succeq C\succ0$.

For a symmetric matrix $H$ whose input block $U$ is positive definite,
define $S_H(K)=L_K\trans H L_K$ and write $G=U^{-1}D$.
The matrix $S_H(K)$ represents the quadratic function
$x\mapsto\cQ_H(x,-Kx)$, so that $\T_K(H)=C+F\trans S_H(K)F$. The following
lemma quantifies how much of the gap to the greedy gain $G$ is removed by
one actor step.

\begin{lemma}\phantomsection\label{lem:gap}%
Let $H$ be symmetric with $\ell I\preceq U\preceq MI$ for scalars
$0<\ell\le M$. Set $G=U^{-1}D$ and
$K^+=K-\alpha(UK-D)$ for $\alpha>0$, and define
$\chi=\max\{|1-\alpha\ell|,|1-\alpha M|\}$. Then
\begin{equation}
 0\preceq S_H(K^+)-S_H(G)
 \preceq\chi^2\bigl[S_H(K)-S_H(G)\bigr].
 \label{eq:gap}
\end{equation}
\end{lemma}
\begin{proof}
Since $U\succ0$ and $D=UG$, expanding $S_H(K)=L_K\trans H L_K$ and
completing the square gives
\[
 S_H(K)-S_H(G)=(K-G)\trans U(K-G)\succeq0,
\]
and the same identity holds with $K^+$ in place of $K$. Using $D=UG$,
the actor step satisfies $K^+-G=(I-\alpha U)(K-G)$. Because $U$ is
symmetric with eigenvalues in $[\ell,M]$, every eigenvalue $\lambda$
of $U$ satisfies $|1-\alpha\lambda|\le\chi$, so diagonalizing $U$
yields $(I-\alpha U)\trans U(I-\alpha U)\preceq\chi^2 U$. Therefore,
\begin{align*}
 0\preceq S_H(K^+)-S_H(G)
 &=(K^+-G)\trans U(K^+-G)\\
 &=(K-G)\trans(I-\alpha U)\trans U\\
 &\quad\times(I-\alpha U)(K-G)\\
 &\preceq\chi^2(K-G)\trans U(K-G)\\
 &=\chi^2\bigl[S_H(K)-S_H(G)\bigr].
\end{align*}
\end{proof}
When $0<\alpha<2/M$, we have $\chi<1$, so \Cref{lem:gap} implies both
monotone improvement $S_H(K^+)\preceq S_H(K)$ and a strict reduction of the
greedy gap. Under the initial Bellman inequality $H_0\succeq\T_{K_0}(H_0)$, this
property preserves $R\preceq U_k\preceq U_0$ at every iteration. Hence,
the same contraction factor $\chi$ holds uniformly, and we obtain the
following global convergence guarantee.

\begin{theorem}\phantomsection\label{thm:main}%
Fix $0<\beta\le1$, and suppose that
\begin{equation}
 H_0\succ0,\qquad H_0\succeq \T_{K_0}(H_0),\qquad
 0<\alpha<2/\lambda_{\max}(U_0).
 \label{eq:init}
\end{equation}
Then the iteration \eqref{eq:algorithm} satisfies the following for all $k\ge0$:
\begin{enumerate}
 \item[(i)] $A-BK_k$ is Schur stable and $H^*\preceq H_{k+1}\preceq H_k$;
 \item[(ii)] the critic error obeys the geometric matrix bound
 \begin{equation}
  0\preceq H_k-H^*\preceq c_0 r_H^k H^*,
  \label{eq:criticrate}
 \end{equation}
 where $r_H = 1 - \beta(1-\chi^2)\frac{\lambda_{\min}(C)}{\lambda_{\max}(H_0)} \in [0,1)$,
 $\chi = \max\{|1-\alpha\lambda_{\min}(R)|,\,|1-\alpha\lambda_{\max}(U_0)|\} \in [0,1)$,
 and $c_0 = \norm{(H^*)^{-1/2}(H_0-H^*)(H^*)^{-1/2}}$;
 \item[(iii)] $\norm{K_k-K^*}=O(r^k)$ for every $r\in(\max\{\chi,r_H\},1)$.
\end{enumerate}
\end{theorem}

The proof of \Cref{thm:main} is given in \Cref{app:thm1} of Appendix.
Notably, the stepsize bound $2/\lambda_{\max}(U_0)$ depends only on the
initial critic and requires no knowledge of the optimal pair $(H^*,K^*)$.
Under this condition, the iteration preserves closed-loop stability and
decreases the critic error monotonically and geometrically from the very
first step. For a fixed admissible $\alpha$, the contraction factor $r_H$
is smallest at $\beta=1$ and approaches one as $\beta$ tends to zero.

\begin{remark}\label{rem:init}%
Given any stabilizing $K_0$, solving the state-space Lyapunov equation
\[
 P_0=Q+K_0\trans RK_0+(A-BK_0)\trans P_0(A-BK_0)
\]
and setting $H_0=C+F\trans P_0F$ yields $H_0=\T_{K_0}(H_0)$. This
construction requires one policy evaluation at initialization; more
generally, any $H_0\succ0$ satisfying the matrix inequality in
\eqref{eq:init} suffices.
\end{remark}

\section{Convergence from an arbitrary positive definite critic}
\label{sec:arbitrary}
\Cref{thm:main} provides an explicit actor stepsize
interval and monotone critic convergence under the initial
Bellman inequality. As shown in \Cref{rem:init},
one way to satisfy this inequality is to evaluate the
initial policy. We now remove the initial Bellman inequality
and allow any $H_0\succ0$ to be chosen independently of
the stabilizing initial gain $K_0$. Without $H_0\succeq\T_{K_0}(H_0)$, the critic
sequence need no longer decrease monotonically, and the explicit bound
$2/\lambda_{\max}(U_0)$ can fail (see \Cref{sec:examples}).
Nevertheless, the following theorem shows that for any fixed
$0<\beta\le1$, all sufficiently small constant actor stepsizes still
preserve closed-loop stability at every iterate and guarantee geometric
convergence to $(H^*,K^*)$.


\begin{theorem}\phantomsection\label{thm:arbitrary}%
Fix $0<\beta\le1$, a stabilizing gain $K_0$, and any $H_0\succ0$. Then
there exists $\bar\alpha>0$ (depending on $\beta$, the problem data, and
$(K_0,H_0)$) such that for every $0<\alpha<\bar\alpha$, the iteration
\eqref{eq:algorithm} satisfies:
\begin{enumerate}
 \item[(i)] $A-BK_k$ is Schur stable for all $k\ge0$, and
 $(H_k,K_k)\to(H^*,K^*)$;
 \item[(ii)] for every $r\in(r_*(\alpha,\beta),1)$, there exists
 $c_r>0$ such that
 \[
  \norm{H_k-H^*}+\norm{K_k-K^*}\le c_r r^k,\qquad \forall k\ge0,
 \]
 where
\begin{equation}
 \begin{aligned}
  r_*(\alpha,\beta)=\max\bigl\{
  &1-\beta+\beta\rho(A-BK^*)^2,\\
  &\rho(I-\alpha U^*)\bigr\}<1.
 \end{aligned}
 \label{eq:localradius}
\end{equation}
\end{enumerate}
\end{theorem}

The proof of \Cref{thm:arbitrary} is given in \Cref{app:thm2} of Appendix.
Unlike \Cref{thm:main}, the critic $H_k$ may increase at first, so
$\alpha$ must be small enough to keep every gain stabilizing. Near
$(H^*,K^*)$, the convergence rate $r_*(\alpha,\beta)$ is determined by the
slower of the critic update and the actor update. As shown in the next
section, the threshold $\bar\alpha$ generally shrinks as $\beta$ decreases.

\section{Stepsize examples and limits}\label{sec:examples}
The following three examples illustrate the sharpness of the hypotheses in
\Cref{thm:main,thm:arbitrary}. First, we show that
without the initial Bellman inequality, the explicit actor stepsize bound
$2/\lambda_{\max}(U_0)$ can lead to divergence for every fixed
$0<\beta\le1$. Second, we demonstrate that the stability threshold
$\bar\alpha$ in \Cref{thm:arbitrary} cannot in general be chosen
uniformly over $0<\beta\le1$. Finally, we show that overrelaxation
($\beta>1$) can cause divergence even when both closed-loop stability and
the initial Bellman inequality hold.

\emph{Divergence for each fixed critic stepsize.}
Let $A=0$, $B=Q=R=1$, $K_0=1/2$ and fix $0<\beta\le1$. Choose
$H_0=\diag(31/\beta,1)$ and $\alpha=1/2$. The initial gain is stabilizing
and $\alpha<2/U_0$. The critic remains diagonal, $H_k=\diag(X_k,U_k)$,
and the updates reduce to
\[
 \begin{aligned}
 K_{k+1}&=(1-\alpha U_k)K_k,\\
 X_{k+1}&=(1-\beta)X_k+\beta,\\
 U_{k+1}&=(1-\beta)U_k+\beta(1+X_k+U_kK_{k+1}^2).
 \end{aligned}
\]
Thus $X_k\ge1$, $K_1=1/4$ and $U_1=32+\beta/16>32$. It follows that
$|K_2|>15/4$ and $U_2\ge(1-\beta+\beta K_2^2)U_1>U_1$.
As long as $U_k>32$ and $|K_k|>1$, the next iterate satisfies
$|K_{k+1}|>15|K_k|$ and $U_{k+1}>(1+224\beta)U_k$. Both sequences
diverge. Hence the interval $0<\alpha<2/U_0$ can fail without the
initial Bellman inequality, for every fixed $\beta$ in the stated range. For each of these initial pairs, \Cref{thm:arbitrary} guarantees
convergence if $\alpha$ is sufficiently small. For $\beta=1$, an explicit
range is $0<\alpha\le1/33$ with the same $H_0=\diag(31,1)$ and $K_0=1/2$.
Indeed, $K_1=(1-\alpha)/2$ and $U_1=32+K_1^2<33$. From then on the
rectangle $0\le K\le1/2$, $2\le U\le33$ is invariant because
$0\le K_{k+1}\le(1-2\alpha)K_k$ and
$2\le U_{k+1}=2+U_kK_{k+1}^2\le2+33/4$. Consequently $K_k\to0$ and
$H_k\to\diag(1,2)$.

\begin{figure}[t]
\centering
\includegraphics[width=\columnwidth]{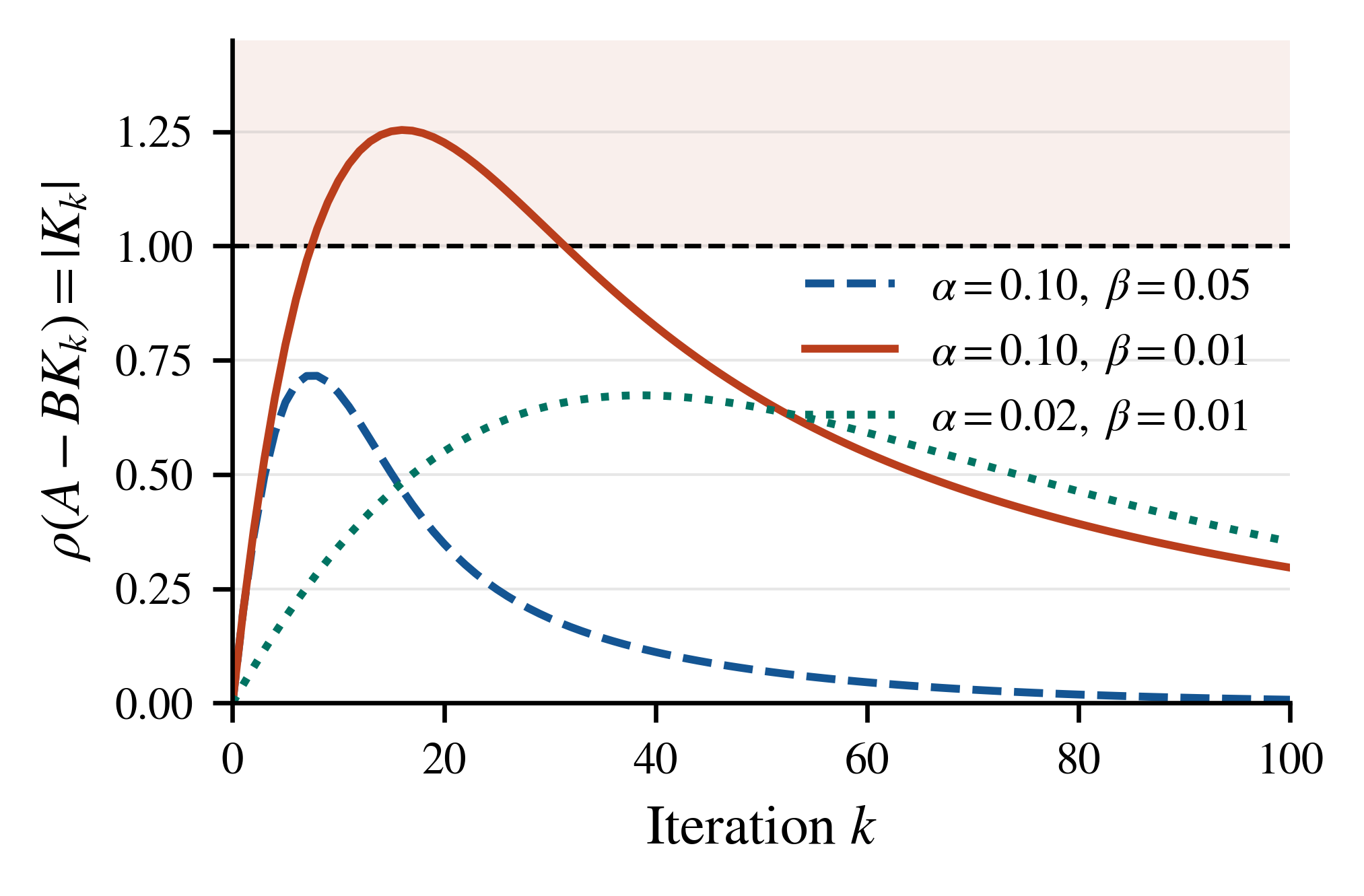}
\caption{Evolution of the closed-loop spectral radius $\rho(A-BK_k)=|K_k|$
for the scalar example with $K_0=0$ and
$H_0=\left[\begin{smallmatrix}5&2\\2&1\end{smallmatrix}\right]$. Reducing
$\beta$ from $0.05$ to $0.01$ at fixed $\alpha=0.10$ induces transient
instability ($\rho>1$ for $8\le k\le 31$) despite eventual convergence,
while shrinking $\alpha$ to $0.02$ preserves Schur stability throughout.}
\label{fig:transient}
\end{figure}

\emph{Dependence on the critic stepsize.}
At $\beta=0$ the critic stays fixed. In the same scalar plant, take
$K_0=0$ and $H_0=\left[\begin{smallmatrix}5&2\\2&1\end{smallmatrix}\right]
\succ0$. With $\beta=0$ the actor satisfies
$K_j=2[1-(1-\alpha)^j]$. For every fixed $0<\alpha<1$, some finite $j$
has $K_j>1$. The finite iterate is continuous in $\beta$, so the same
gain remains destabilizing for all sufficiently small positive $\beta$.
Thus even for a fixed initial pair, an actor stepsize bound guaranteeing
stability in \Cref{thm:arbitrary} cannot in general be chosen
uniformly for $0<\beta\le1$. \Cref{fig:transient} illustrates this
transient destabilization: reducing $\beta$ at fixed $\alpha=0.10$ pushes
$\rho(A-BK_k)$ above unity for $8\le k\le31$ even though the iterates
eventually converge, whereas reducing $\alpha$ alongside $\beta$ restores
Schur stability at every iteration.

\emph{Overrelaxation.}
For each $\beta>1$, choose $0<s<1$ with $\beta(1+s^2)>2$. Since $A=\diag(s,-s)$ is Schur stable, the plant $(A,B)$ with $B=0$ is stabilizable. Set $Q=I_2$, $R=1$ and
$K_0=0$. For $p=(1-s^2)^{-1}$ the optimal critic is
$H^*=\diag(p,p,1)$. Initialize $H_0=H^*+\diag(S,0)$ with
\[
 S=\begin{bmatrix}1&\varepsilon\\\varepsilon&1\end{bmatrix},
 \qquad 0<\varepsilon<\frac{1-s^2}{1+s^2}.
\]
Since $S-A\trans S A\succ0$, this positive definite initial critic
satisfies $H_0\succeq\T_{K_0}(H_0)$. The gain stays zero for every
$\alpha$, but the off-diagonal entry of the state block satisfies
\[
 (H_k-H^*)_{12}=\varepsilon[1-\beta(1+s^2)]^k .
\]
Its magnitude diverges. Thus even a stabilizing gain and a Bellman
upper bound do not suffice for a general convergence guarantee under
overrelaxation.

\section{Conclusion}
In this paper, we studied the closed-loop stability and convergence of a
coupled single-loop actor-critic iteration for the undiscounted discrete-time
LQR problem, in which each iteration pairs a single action-gradient step
with a single relaxed Bellman backup. When the initial critic satisfies a
Bellman inequality, we established an explicit actor stepsize interval
that guarantees Schur stability at every iterate, monotone critic decrease,
and geometric convergence to the optimal pair from the first iteration.
When this inequality is dropped, we proved that for any fixed critic
stepsize up to unity, any stabilizing initial gain, and any positive
definite initial critic, all sufficiently small constant actor stepsizes
still preserve stability throughout and yield geometric convergence.

Our examples further demonstrate the sharpness of these conditions with
respect to critic initialization, small critic stepsizes, and
overrelaxation. Extending this coupled stability analysis to model-free
settings with stochastic or approximate Bellman updates is a natural
direction for future work.
\appendix

\subsection{Proof of \texorpdfstring{\Cref{thm:main}}{\Cref{thm:main}}}\label{app:thm1}
Set $\ell=\lambda_{\min}(R)$, $M=\lambda_{\max}(U_0)$, and
$b=\lambda_{\min}(C)/\lambda_{\max}(H_0)$. We first prove~(i). Since
$H_0\succ0$, condition \eqref{eq:init} implies
$H_0\succeq\T_{K_0}(H_0)=C+\Phi_{K_0}\trans H_0\Phi_{K_0}\succeq C$.
In particular $U_0\succeq R$, so $M\ge\ell>0$, and $0<\alpha<2/M$ yields
$0\le\chi<1$. Suppose $C\preceq H_k\preceq H_0$ and $\T_{K_k}(H_k)\preceq H_k$.
Then $R\preceq U_k\preceq U_0$, and \Cref{lem:gap} with $\chi<1$ implies
$S_{H_k}(K_{k+1})\preceq S_{H_k}(K_k)$. Hence
$C\preceq\T_{K_{k+1}}(H_k)\preceq\T_{K_k}(H_k)\preceq H_k$.
Since $H_{k+1}$ is a convex combination of $H_k$ and $\T_{K_{k+1}}(H_k)$,
\[
 C\preceq\T_{K_{k+1}}(H_k)\preceq H_{k+1}\preceq H_k .
\]
For each fixed $K$ the operator $\T_K$ preserves matrix order, whence
$\T_{K_{k+1}}(H_{k+1})\preceq\T_{K_{k+1}}(H_k)\preceq H_{k+1}$.
This completes the induction. Consequently,
\[
 H_k-\Phi_{K_k}\trans H_k\Phi_{K_k}\succeq C\succ0 .
\]
The discrete Lyapunov inequality makes $\Phi_{K_k}$ Schur stable. Its
nonzero eigenvalues coincide with those of $FL_{K_k}=A-BK_k$, which proves
closed-loop stability at every iteration. Iterating the same inequality
with $K_k$ held fixed gives
\[
 H_k\succeq \sum_{t=0}^{\infty}(\Phi_{K_k}^t)\trans C\Phi_{K_k}^t
 =H^{K_k}\succeq H^* ,
\]
where $H^{K_k}$ is the exact action-value matrix of $K_k$, and the final
inequality holds for every first state--input pair by optimality of the
continuation policy $K^*$.

To establish~(ii), write $G_k=U_k^{-1}D_k$. Completing the square gives
$S_{H_k}(G_k)\preceq S_{H_k}(K^*)$. Rearranging \eqref{eq:gap},
substituting $S_{H_k}(G_k)\preceq S_{H_k}(K^*)$, and applying
$C+F\trans(\cdot)F$ gives
\begin{align*}
 \T_{K_{k+1}}(H_k)
 &\preceq \chi^2\T_{K_k}(H_k)+(1-\chi^2)\T_{K^*}(H_k)\\
 &\preceq \chi^2 H_k+(1-\chi^2)\T_{K^*}(H_k),
\end{align*}
where the second line uses $\T_{K_k}(H_k)\preceq H_k$. Substituting this
bound into $H_{k+1}=(1-\beta)H_k+\beta\T_{K_{k+1}}(H_k)$ yields
\[
 H_{k+1}\preceq (1-\eta)H_k+\eta\T_{K^*}(H_k),
 \qquad \eta=\beta(1-\chi^2).
\]
Write $\Delta_k=H_k-H^*$ and $\Phi_*=\Phi_{K^*}$. Subtracting
$H^*=(1-\eta)H^*+\eta\T_{K^*}(H^*)$ gives
\begin{equation}
 0\preceq\Delta_{k+1}
 \preceq (1-\eta)\Delta_k+\eta\Phi_*\trans\Delta_k\Phi_* .
 \label{eq:comparison}
\end{equation}
Since $C\succeq\lambda_{\min}(C)I$ and
$H^*\preceq H_0\preceq\lambda_{\max}(H_0)I$, we have $C\succeq bH^*$,
and hence $\Phi_*\trans H^*\Phi_*=H^*-C\preceq(1-b)H^*$.
If $\Delta_k\preceq cH^*$, then \eqref{eq:comparison} gives
$\Delta_{k+1}\preceq\bigl[(1-\eta)+\eta(1-b)\bigr]cH^*=c r_H H^*$.
At $k=0$, since $(H^*)^{-1/2}\Delta_0(H^*)^{-1/2}\preceq c_0 I$,
congruence by $(H^*)^{1/2}$ yields $\Delta_0\preceq c_0 H^*$.
Induction proves \eqref{eq:criticrate}. Also $0<b\le1$, so $0\le r_H<1$.

Finally, for~(iii), the equality $D^*=U^* K^*$ gives
\begin{equation}
 \begin{aligned}
 K_{k+1}-K^*&=(I-\alpha U_k)(K_k-K^*)\\
 &\quad+\alpha\bigl[(D_k-D^*)-(U_k-U^*)K^*\bigr].
 \end{aligned}
 \label{eq:actorerror}
\end{equation}
From \eqref{eq:criticrate} we have $\norm{\Delta_k}\le c_0 r_H^k\norm{H^*}$.
Every block of $\Delta_k$ has norm at most $\norm{\Delta_k}$, and
$\norm{I-\alpha U_k}\le\chi$. Thus $e_k=\norm{K_k-K^*}$ satisfies
$e_{k+1}\le\chi e_k+d r_H^k$, where
$d=\alpha(1+\norm{K^*})c_0\norm{H^*}$. Unrolling yields
\[
 e_k\le\chi^k e_0+d\sum_{j=0}^{k-1}\chi^{k-1-j}r_H^j .
\]
For any $r\in(\max\{\chi,r_H\},1)$, we have $\chi<r$ and $r_H/r<1$, so
\[
 \sum_{j=0}^{k-1}\chi^{k-1-j}r_H^j
 \le r^{k-1}\sum_{j=0}^{k-1}(r_H/r)^j
 \le \frac{r^{k-1}}{1-r_H/r},
\]
which establishes the geometric bound for the gain.

\subsection{Proof of \texorpdfstring{\Cref{thm:arbitrary}}{\Cref{thm:arbitrary}}}\label{app:thm2}
Write $E_k=H_k-H_{k-1}$ for $k\ge1$ and $\mu=\lambda_{\min}(C)>0$.
The linear map $\mathcal L_{\beta,K}$ preserves matrix order because
$0<\beta\le1$. Thus $H_0\succ0$ implies $H_k\succeq\beta C$ for every
$k\ge1$. Whenever $\alpha\lambda_{\max}(U_k)<2$, \Cref{lem:gap}
gives $\T_{\beta,K_{k+1}}(H_k)\preceq\T_{\beta,K_k}(H_k)$.
Subtracting $H_k=\T_{\beta,K_k}(H_{k-1})$ yields
\begin{equation}
 E_{k+1}\preceq\mathcal L_{\beta,K_k}(E_k),\qquad k\ge1 .
 \label{eq:increment}
\end{equation}
Note that this comparison allows $E_k$ to have positive eigenvalues.

Next, fix $M\ge\mu$, set $t=\beta\mu/(8M)$ and $\gamma=1-\beta\mu/(2M)$,
and take $0<\alpha<1/M$. Suppose that at some index $b\ge2$,
\begin{equation}
 H_{b-1}\preceq MI,\qquad H_b\preceq MI,\qquad
 E_b\preceq tH_{b-1}.
 \label{eq:entry}
\end{equation}
We claim that, for all $k\ge b$,
\begin{equation}
 H_k\preceq 2MI,\qquad E_k\preceq t\gamma^{k-b}H_{k-1}.
 \label{eq:tail}
\end{equation}
These inequalities hold at $b$. If they hold through $k$, then
$U_k\preceq 2MI$ and $\alpha<1/M$ give $\alpha\lambda_{\max}(U_k)<2$,
so \eqref{eq:increment} applies. Since
$\mathcal L_{\beta,K_k}(H_{k-1})=H_k-\beta C$ and
$\beta C\succeq\beta\mu I=(1-\gamma)(2MI)\succeq(1-\gamma)H_k$,
order preservation gives
\[
 E_{k+1}\preceq t\gamma^{k-b}(H_k-\beta C)
              \preceq t\gamma^{k+1-b}H_k .
\]
It follows that $H_{k+1}\preceq(1+t\gamma^{k+1-b})H_k$. Using $1+x\le e^x$,
the product of these scalar factors from $b$ onward is at most
$\exp\bigl(t\sum_{j=1}^{\infty}\gamma^j\bigr)\le\exp\bigl(t/(1-\gamma)\bigr)=e^{1/4}<2$.
Since $H_b\preceq MI$, this also proves $H_{k+1}\preceq2MI$ and completes
the induction.

In particular, $E_k\preceq2Mt\gamma^{k-b}I$ for $k\ge b$. Setting
$\tilde H_k=H_k+\frac{2Mt\,\gamma^{k+1-b}}{1-\gamma}I$, we have
$\tilde H_{k+1}-\tilde H_k=E_{k+1}-2Mt\gamma^{k+1-b}I\preceq0$, so
$\{\tilde H_k\}_{k\ge b}$ decreases in Loewner order and is bounded below
by $\beta C$. It converges in finite dimension, and the scalar correction
vanishes, so $H_k$ has a limit $H_\infty\succeq\beta C$. Moreover,
$E_k/\beta\preceq(2Mt/\beta)I=\tfrac14\mu I$ for $k\ge b$. Rearranging
the relaxed backup therefore gives a strict Lyapunov inequality for each
gain in the tail,
\begin{equation}
 H_{k-1}-\Phi_{K_k}\trans H_{k-1}\Phi_{K_k}
 = C-\frac{E_k}{\beta}\succeq \tfrac34\mu I,\qquad k\ge b .
 \label{eq:tailstable}
\end{equation}
Since $b\ge2$ gives $H_{k-1}\succeq\beta C\succ0$ and the nonzero
eigenvalues of $\Phi_{K_k}=L_{K_k}F$ coincide with those of
$FL_{K_k}=A-BK_k$, both $\Phi_{K_k}$ and $A-BK_k$ are Schur stable
for $k\ge b$.

To verify that \eqref{eq:entry} is reached from the given initialization,
set $\alpha=0$ temporarily and denote the resulting critic by $H_j(0)$.
The gain stays at $K_0$, and its exact action-value matrix $H^{K_0}$
is a fixed point of $\T_{\beta,K_0}$. Hence
\[
 H_j(0)-H^{K_0}=\mathcal L_{\beta,K_0}^{\,j}(H_0-H^{K_0}) .
\]
The congruence $W\mapsto\Phi_{K_0}\trans W\Phi_{K_0}$ has spectral
radius at most $\rho(\Phi_{K_0})^2$ by vectorization. Spectral mapping
and $0<\beta\le1$ give
$\rho(\mathcal L_{\beta,K_0})\le1-\beta+\beta\rho(\Phi_{K_0})^2<1$.
Thus $H_j(0)\to H^{K_0}\succeq C$ and $E_j(0)\to0$. Set
$M=2\norm{H^{K_0}}$. All three inequalities of \eqref{eq:entry} are
strict for some finite $b\ge2$ along this reference trajectory.
The iterates through $b$ are polynomials in $\alpha$ for fixed $\beta$.
Continuity then gives a $\delta>0$ such that \eqref{eq:entry} holds
and all gains through $b$ are Schur stabilizing for $0\le\alpha<\delta$.
Taking $\bar\alpha=\min\{\delta,1/M\}$ proves entry and stability at
every index along the actual iteration.

We now identify the limit $H_\infty$. Let $U_\infty,D_\infty$ denote the
corresponding blocks of $H_\infty$ and set $G_\infty=U_\infty^{-1}D_\infty$.
Since $\beta R\preceq U_k\preceq 2MI$ for $k\ge b$ and $\alpha<1/M$,
\[
 \norm{I-\alpha U_k}\le
 q:=\max\{|1-\alpha\beta\lambda_{\min}(R)|,\,|1-2\alpha M|\}<1 .
\]
The actor update gives
\[
 K_{k+1}-G_\infty=(I-\alpha U_k)(K_k-G_\infty)+\alpha(D_k-U_kG_\infty),
\]
where $\alpha(D_k-U_kG_\infty)\to\alpha(D_\infty-U_\infty G_\infty)=0$.
Taking norms yields $\norm{K_{k+1}-G_\infty}\le q\norm{K_k-G_\infty}+w_k$
for $k\ge b$, where $w_k=\alpha\norm{D_k-U_kG_\infty}\to0$. Since $q<1$,
it follows that $K_k\to G_\infty$.
Taking limits in the relaxed critic update and canceling $\beta>0$ yields
$H_\infty=C+\Phi_{G_\infty}\trans H_\infty\Phi_{G_\infty}$.
In particular $H_\infty\succeq C$ and $G_\infty$ is stabilizing by the
strict Lyapunov equality. Set $P_\infty=S_{H_\infty}(G_\infty)=L_{G_\infty}\trans H_\infty L_{G_\infty}$.
Since $\Phi_{G_\infty}=L_{G_\infty}F$, the limit equation rewrites as
$H_\infty=C+F\trans P_\infty F$, whose blocks are
$X_\infty=Q+A\trans P_\infty A$, $D_\infty=B\trans P_\infty A$, and
$U_\infty=R+B\trans P_\infty B$. Using $D_\infty=U_\infty G_\infty$,
expanding $P_\infty=L_{G_\infty}\trans H_\infty L_{G_\infty}$ yields
\begin{align*}
 P_\infty &= X_\infty - D_\infty\trans U_\infty^{-1} D_\infty
 \\&= Q + A\trans P_\infty A
   - A\trans P_\infty B(R+B\trans P_\infty B)^{-1} B\trans P_\infty A,
\end{align*}
with associated gain $G_\infty=(R+B\trans P_\infty B)^{-1}B\trans P_\infty A$.
Since $G_\infty$ is stabilizing, $P_\infty$ is the unique stabilizing
solution $P^*$ of the discrete algebraic Riccati equation. It follows
that $H_\infty=H^*$ and $G_\infty=K^*$, which proves~(i).

Finally, to prove~(ii), set $W_k=H_k-H^*$ and $Y_k=K_k-K^*$, and write
$W_{21}$ and $W_{22}$ for the $(2,1)$ and $(2,2)$ blocks of any symmetric
matrix $W\in\R^{(n+m)\times(n+m)}$, so that $(W_k)_{21}=D_k-D^*$ and
$(W_k)_{22}=U_k-U^*$. Substituting $U_k=U^*+(W_k)_{22}$ into
\eqref{eq:actorerror} gives the actor error recursion with quadratic
remainder $\xi_k^K=-\alpha(W_k)_{22}Y_k$. For the critic error, write
$H_k=H^*+W_k$ and $\Delta L_k=L_{K_{k+1}}-L_{K^*}=[0,\,-Y_{k+1}\trans]\trans$.
Using $D^*=U^*K^*$, completing the square as in the proof of
\Cref{lem:gap} gives
$S_{H^*}(K_{k+1})-S_{H^*}(K^*)=Y_{k+1}\trans U^*Y_{k+1}$, and hence
\begin{equation*}
 \begin{aligned}
  S_{H_k}(K_{k+1})-S_{H^*}(K^*)
  &= L_{K^*}\trans W_k L_{K^*} + Y_{k+1}\trans U^* Y_{k+1}\\
  &\quad +\Delta L_k\trans W_k L_{K_{k+1}}
         +L_{K^*}\trans W_k\Delta L_k .
 \end{aligned}
\end{equation*}
Subtracting $H^*=(1-\beta)H^*+\beta(C+F\trans S_{H^*}(K^*)F)$ from the
critic update and combining both recursions yields
\begin{equation*}
 \begin{aligned}
  W_{k+1} &= \mathcal L_{\beta,K^*}(W_k) + \xi_k^H,\\
  Y_{k+1} &= (I-\alpha U^*)Y_k\\
          &\quad +\alpha\bigl[(W_k)_{21}-(W_k)_{22}K^*\bigr] + \xi_k^K,
 \end{aligned}
\end{equation*}
where $\xi_k^K=-\alpha(W_k)_{22}Y_k$ and
\[
 \xi_k^H=\beta F\trans\bigl(Y_{k+1}\trans U^* Y_{k+1}
 +\Delta L_k\trans W_k L_{K_{k+1}}
 +L_{K^*}\trans W_k\Delta L_k\bigr)F.
\]
Writing $\zeta_k=(W_k,Y_k)$ and $\xi_k=(\xi_k^H,\xi_k^K)$, we obtain
$\zeta_{k+1}=\mathcal J\zeta_k+\xi_k$, where the linear map $\mathcal J$
on pairs $(W,Y)$ has the block-triangular form
\[
 \mathcal J\begin{bmatrix}W\\ Y\end{bmatrix}
 =\begin{bmatrix}\mathcal L_{\beta,K^*} & 0\\ \mathcal C & \mathcal A\end{bmatrix}
  \begin{bmatrix}W\\ Y\end{bmatrix},
\]
with $\mathcal C(W)=\alpha(W_{21}-W_{22}K^*)$ and
$\mathcal A(Y)=(I-\alpha U^*)Y$. Since $\zeta_k\to0$, \eqref{eq:actorerror}
implies $\norm{Y_{k+1}}=O(\norm{W_k}+\norm{Y_k})$, and hence
$\norm{\xi_k^H}+\norm{\xi_k^K}=O((\norm{W_k}+\norm{Y_k})^2)$.

Because $\mathcal J$ is block lower triangular, its eigenvalues are those
of $\mathcal L_{\beta,K^*}$ and $\mathcal A$, so
$\rho(\mathcal J)\le\max\{\rho(\mathcal L_{\beta,K^*}),\,\rho(\mathcal A)\}$.
As for $\mathcal L_{\beta,K_0}$ above,
$\rho(\mathcal L_{\beta,K^*})\le1-\beta+\beta\rho(A-BK^*)^2<1$.
By vectorization, $\mathcal A$ has spectral radius
$\rho(\mathcal A)=\rho(I-\alpha U^*)=\norm{I-\alpha U^*}\le q<1$, where
the inequality follows by letting $k\to\infty$ in $\norm{I-\alpha U_k}\le q$.
Thus
\begin{align*}
 \rho(\mathcal J)
 &\le \max\bigl\{1-\beta+\beta\rho(A-BK^*)^2,\,\rho(I-\alpha U^*)\bigr\}
 \\&= r_*(\alpha,\beta)<1,
\end{align*}
where $r_*(\alpha,\beta)$ is defined in \eqref{eq:localradius}.
Fix $r\in(r_*(\alpha,\beta),1)$ and choose
$\tilde r\in(r_*(\alpha,\beta),r)$. Since $\rho(\mathcal J)<\tilde r$,
there exists a norm $\lVert\cdot\rVert_*$ on the space of pairs $(W,Y)$
whose induced operator norm satisfies $\lVert\mathcal J\rVert_*\le\tilde r$ \cite{horn}.
By norm equivalence in finite dimension, there exist $c_1,c_2>0$ such that
$c_1(\norm{W}+\norm{Y})\le\lVert(W,Y)\rVert_*\le c_2(\norm{W}+\norm{Y})$
for all $(W,Y)$. Consequently,
$\lVert\xi_k\rVert_*=O(\lVert\zeta_k\rVert_*^2)$; since $\zeta_k\to0$,
there exists $k_0\ge1$ such that
$\lVert\xi_k\rVert_*\le(r-\tilde r)\lVert\zeta_k\rVert_*$ for all
$k\ge k_0$. Then
\[
 \lVert\zeta_{k+1}\rVert_*
 \le\lVert\mathcal J\rVert_*\lVert\zeta_k\rVert_*+\lVert\xi_k\rVert_*
 \le r\lVert\zeta_k\rVert_*,\qquad \forall k\ge k_0,
\]
so $\lVert\zeta_k\rVert_*\le r^{k-k_0}\lVert\zeta_{k_0}\rVert_*$ and
hence $\norm{H_k-H^*}+\norm{K_k-K^*}\le\frac{\lVert\zeta_{k_0}\rVert_*}{c_1 r^{k_0}}r^k$
for all $k\ge k_0$. Setting
\[
 \begin{aligned}
  c_r=\max\biggl\{&1,\,\frac{\lVert\zeta_{k_0}\rVert_*}{c_1 r^{k_0}},\\
  &\max_{0\le k<k_0}\frac{\norm{H_k-H^*}+\norm{K_k-K^*}}{r^k}\biggr\}>0
 \end{aligned}
\]
covers both $0\le k<k_0$ and $k\ge k_0$ and yields
$\norm{H_k-H^*}+\norm{K_k-K^*}\le c_r r^k$ for all $k\ge0$.

\end{document}